\documentclass[aps,prl,reprint,letterpaper,longbibliography,nofootinbib,floatfix,preprintnumbers]{revtex4-2}

\usepackage[T1]{fontenc}
\usepackage{lmodern}
\usepackage{amsmath,amssymb,bm,mathtools,array,booktabs}
\usepackage{graphicx}
\usepackage{microtype}
\usepackage{xcolor}
\usepackage{tikz}
\usepackage[colorlinks=true,linkcolor=blue!55!black,citecolor=blue!55!black,
  urlcolor=blue!55!black]{hyperref}

\newcommand{\dd}{\mathrm d}
\newcommand{\ii}{\mathrm i}
\newcommand{\ee}{\mathrm e}
\newcommand{\bs}{\bm{s}}
\newcommand{\cA}{\mathcal A}

\newcommand{\cM}{\mathcal M}
\newcommand{\cO}{\mathcal O}
\newcommand{\cP}{\mathcal P}
\newcommand{\cU}{\mathcal U}
\newcommand{\cX}{\mathcal X}

\DeclareRobustCommand{\orcidlink}[1]{%
  \,\href{https://orcid.org/#1}{%
    \raisebox{-0.2ex}{\begin{tikzpicture}[x=1pt,y=1pt]
      \fill[lime!70!green!85!black] (0,0) circle (4.5);
      \draw[white,line width=0.65pt] (-1.8,-2.0) -- (-1.8,0.9);
      \fill[white] (-1.8,1.9) circle (0.45);
      \draw[white,line width=0.65pt] (-0.3,-2.0) -- (-0.3,2.0) -- (1.0,2.0)
        arc (90:-90:2.0) -- cycle;
    \end{tikzpicture}}%
  }%
}
\begin{document}

\preprint{KA-TP-46-2026, P3H-26-109}

\title{Fast Multiloop Phase-Space Interpolation from Schwinger Parameters}

\author{Yingxuan Xu\orcidlink{0000-0001-6135-8864}}
\email{yingxuan.xu@kit.edu}
\affiliation{Institute for Theoretical Physics, KIT, Wolfgang-Gaede-Stra{\ss}e 1, 76131 Karlsruhe, Germany}

\begin{abstract}
Evaluating multiloop scattering amplitudes across phase space is a major bottleneck for precision collider predictions.
Conventional interpolation struggles in high dimensions and near physical thresholds, where branch cuts spoil smooth approximation.
In Schwinger parametrization, this kinematic dependence becomes much simpler, allowing a small set of reference amplitudes to reconstruct the full phase-space region, even near thresholds and narrow resonances.
We apply the method to two-loop contributions to Higgs-pair, bare diphoton, and triple-Higgs production.
With fewer than $100$ reference amplitudes, the method evaluates $10^4\text{--}10^5$ phase-space points in seconds to minutes on a laptop.
\end{abstract}

\maketitle

\section*{Introduction}

Precision tests at the LHC rely on accurate predictions for differential cross sections.
Obtaining them via Monte Carlo phase-space integration requires evaluating multiloop scattering amplitudes hundreds of thousands of times.
This becomes a serious bottleneck when multiple internal mass scales or many external legs are present.
Analytic reductions and differential equations~\cite{Passarino:1978jh,Chetyrkin:1981qh,Laporta:2000dsw,Henn:2013pwa,Klappert:2020nbg} allow fast evaluations once the integrals are known, but become challenging for multiscale processes, whereas direct numerical integration~\cite{Borowka:2017idc,Capatti:2019ypt,Liu:2022chg,Xu:2026pnn} applies to general mass configurations yet remains too slow to run at every event.

Conventional calculations therefore evaluate the amplitude at selected kinematic points and interpolate across phase space with polynomials, radial basis functions, or neural networks~\cite{Badger:2020uuv,Maitre:2021icr,Maitre:2023nzg,Breso:2024vau}.
However, because these methods rely mainly on the amplitude values without using its underlying analytic structure, threshold cusps and branch cuts remain challenging, and scaling to high-dimensional phase space requires rapidly growing numbers of reference points.
Can we instead construct an approximation directly from a representation of the amplitude?

Recently, Ref.~\cite{Xu:2026pnn} showed that Schwinger parametrization~\cite{Schwinger:1951nm} expresses the amplitude at all phase-space points over a single fixed domain, with all dependence on the external momenta carried by an explicit function inside the integral.
Approximating that function directly makes it possible to reconstruct the amplitude across phase space from a small set of reference evaluations.

We illustrate this mechanism on a one-loop bubble integral across its threshold and apply it at two loops to Higgs-pair, bare diphoton, and triple-Higgs amplitudes with exact heavy-quark mass.

\section*{Approximating Amplitudes in Schwinger Parameters}

After integrating out the loop momenta and the overall scale analytically~\cite{Xu:2026pnn}, an $L$-loop amplitude can be written as an integral over a fixed domain $\cX_L$,
\begin{equation}
  \cA_L(\bs) = \int_{\cX_L} \dd\mu(x)\, f(x;\bs),
  \label{eq:general-amp}
\end{equation}
where $\cX_L$ is the Schwinger-parameter space built from the integration simplices of the diagrams, $\dd\mu(x)$ is the integration measure, $x$ denotes the simplex coordinates, and $\bs$ the external kinematics.
At fixed $x$, the function $f(x;\bs)$ is a sum over diagrams $G$ of terms of the form $N(x;\bs)\,[\Phi_G(x;\bs)-\ii 0]^{\kappa}$ or $N(x;\bs)\ln[\Phi_G(x;\bs)-\ii 0]$.
Here the exponents $\kappa$ depend only on the diagram, numerator degree, and spacetime dimension, the coefficients $N$ vary smoothly with $\bs$, and
\begin{equation}
  \Phi_G(x;\bs) = \frac{\mathcal{F}_G(\alpha(x);\bs)}{\mathcal{U}_G(\alpha(x))},
  \label{eq:phi-def}
\end{equation}
where $\mathcal{U}_G$ and $\mathcal{F}_G$ are the first and second Symanzik polynomials in the Schwinger parameters $\alpha(x)$.
Because $\mathcal{F}_G$ is linear in the Mandelstam invariants, $\Phi_G(x;\bs)$ is linear in $\bs$ at fixed $x$.

Away from zeros of $\Phi_G$ (consistent with the $-\ii 0$ prescription), $f(x;\bs)$ is smooth in $\bs$ on the fixed domain $\cX_L$, so across a kinematic region it can be approximated by a linear combination of its values at $r$ reference points $\bs_1,\dots,\bs_r$~\cite{Sarkar:2020nav,Christiansen:2025rb},
\begin{equation}
  f(x;\bs) \approx \sum_{j=1}^{r} c_j(\bs)\,f(x;\bs_j).
  \label{eq:low-rank-sep}
\end{equation}
Integrating both sides over $\cX_L$ immediately yields $\cA_L(\bs) \approx \sum_{j=1}^{r} c_j(\bs)\,\cA_L(\bs_j)$, with the same kinematic coefficients $c_j(\bs)$.

How can $c_j(\bs)$ be determined at a new kinematic point $\bs$ without integrating over $\cX_L$?
Because Eq.~\eqref{eq:low-rank-sep} holds pointwise in $x$, matching it at $n \ge r$ points $x_1,\dots,x_n \in \cX_L$ gives a linear system for $c_j(\bs)$.
Solving this linear system yields $c_j(\bs) = \sum_{a=1}^{n} M_{ja}\,f(x_a;\bs)$, with the matrix $M$ independent of $\bs$ and built from $f(x_a;\bs_j)$ at $\bs_1,\dots,\bs_r$ (Appendix~\ref{app:cubature}).
Reordering the sums gives the Schwinger-parameter (SP) approximation,
\begin{equation}
  \cA_L(\bs) \approx \sum_{a=1}^{n} w_a \, f(x_a;\bs),
  \label{eq:headline-cubature}
\end{equation}
where the weights $w_a = \sum_{j=1}^{r} M_{ja}\,\cA_L(\bs_j)$ are fixed once from the $r$ reference amplitudes.

Unlike fits using generic polynomials or radial basis functions, Eq.~\eqref{eq:headline-cubature} expands $\cA_L(\bs)$ directly in $f(x_a;\bs)$, which already encodes the internal masses, external invariants, and threshold structure.
Moreover, sampling $f(x;\bs)$ alone suffices to fix $r$, $\bs_j$, and $x_a$ before computing any multiloop integral~\cite{Chaturantabut:2010deim,Drmac:2016qdeim,Hernandez:2017ecm} (Appendix~\ref{app:cubature}), leaving only the $r$ reference amplitudes $\cA_L(\bs_j)$ to be evaluated by any available analytic or numerical method.

\section*{Resolving Physical Thresholds and Narrow Resonances}

At first sight, a finite sum~\eqref{eq:headline-cubature} might still seem unable to reproduce a branch point.
To see why this approximation behaves so differently near a physical threshold, consider the simplest loop integral with a branch cut.
Working in units of the internal mass $m=1$, the renormalized equal-mass one-loop bubble integral with external momentum $p$ ($p^2=s$) is
\begin{equation}
  \begin{aligned}
    I(s) &= \int\frac{\dd^4\ell}{\ii\pi^2}
    \left[\frac{1}{(\ell^2-1)[(\ell+p)^2-1]}
    - \frac{1}{(\ell^2-1)^2}\right] \\
    &= -\int_0^1 \dd x \, \ln\bigl[\Phi(x;s) - \ii 0\bigr],
  \end{aligned}
  \label{eq:bubble-def}
\end{equation}
where $\Phi(x;s) = 1 - s\,x(1-x)$ in Eq.~\eqref{eq:phi-def} is linear in $s$.
Its exact analytic value (Appendix~\ref{app:1d}) is real below the pair-production threshold $s=4$ and complex above it.
Near $s=4$, the real part forms a sharp square-root cusp with diverging slope,
\begin{equation}
  \operatorname{Re} I(s) = 2 - \frac{\pi}{2}\sqrt{4-s} + \cO(4-s)
  \qquad (s < 4),
  \label{eq:bubble-cusp}
\end{equation}
while the imaginary part vanishes for $s<4$ and rises with a diverging slope above threshold,
\begin{equation}
  \operatorname{Im} I(s) = \frac{\pi}{2}\sqrt{s-4} + \cO\bigl((s-4)^{3/2}\bigr)
  \qquad (s > 4).
  \label{eq:bubble-onset}
\end{equation}

\begin{figure*}[t]
  \centering
  \includegraphics[width=\textwidth]{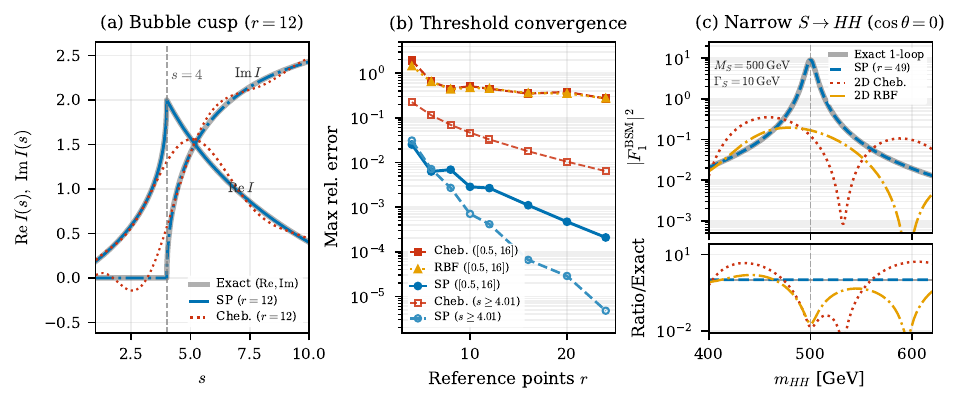}
  \caption{(a) Real and imaginary parts of the one-loop equal-mass bubble integral ($m=1$) across $s=4$ at $r=12$. (b) Maximum relative error versus $r$ on $[0.5,16]$ and $[4.01,16]$, comparing the Schwinger-parameter approximation (SP) with Chebyshev and RBF fits. (c) Magnitude squared of the one-loop $gg\to HH$ form factor $F_1^{\mathrm{BSM}}$ with an interfering scalar ($M_S=500\,\mathrm{GeV}$, $\Gamma_S=10\,\mathrm{GeV}$) at $\cos\theta=0$ and its ratio to the exact result, from $r=49$ full reference amplitudes (without separating triangle and box) across $(m_{HH},\cos\theta)\in[360,760]\,\mathrm{GeV}\times[-0.9,0.9]$.}
  \label{fig:1d-bubble}
\end{figure*}

When $I(s)$ is interpolated directly across $s\in[0.5,16]$, the square-root singularity at $s=4$ slows Chebyshev polynomials and cubic radial basis functions (RBF) to algebraic convergence.
Direct Chebyshev interpolation rounds off the cusp and generates unphysical imaginary parts below threshold, and with $24$ reference points both fits remain near a relative error of $2.7\times 10^{-1}$ (Fig.~\ref{fig:1d-bubble}).

To apply Eq.~\eqref{eq:headline-cubature} across $s=4$, note that on the real interval $[0,1]$ the factor $\Phi(x;s)$ changes sign at $s$-dependent zeros for $s > 4$, preventing a smooth approximation across $s$.
Following Ref.~\cite{Xu:2026pnn}, we deform the contour into the complex plane with parameter $\lambda > 0$ so that $\operatorname{Im}\Phi < 0$ while keeping $x=0,1$ fixed,
\begin{equation}
  z(x) = x + \ii\lambda\, x(1-x)(1-2x).
  \label{eq:1d-contour}
\end{equation}
Along this contour, $\Phi(z(x);s)=1-s\,z(x)[1-z(x)]$ satisfies $\operatorname{Im}\Phi = -s\lambda\,x(1-x)(1-2x)^2 < 0$ on $(0,1)$ for $s>0$, except at $x=1/2$.
There $\Phi(1/2;s) = 1 - s/4$ vanishes at $s=4$, forming the Landau pinch~\cite{Landau:1959fi}.
Parametrizing the deformed contour by $x\in[0,1]$ puts Eq.~\eqref{eq:bubble-def} into the form~\eqref{eq:general-amp} with $f(x;s) = -(\dd z/\dd x)\ln\bigl[\Phi(z(x);s)\bigr]$.
By Cauchy's theorem, $\int_0^1 \dd x\,f(x;s) = I(s)$ for all $s>0$.

Since $\Phi(z(x_a);s) = 1 - s/s_a$, Eq.~\eqref{eq:headline-cubature} approximates $I(s)$ as a finite sum of logarithms,
\begin{equation}
  I(s) \approx -\sum_{a=1}^{n} w_a z'(x_a)\,\ln\!\left(1 - \frac{s}{s_a}\right),
  \label{eq:1d-log-sum}
\end{equation}
with complex branch points $s_a = \Bigl(z(x_a)[1 - z(x_a)]\Bigr)^{-1}$ and $z' = \dd z/\dd x$.
Because $\operatorname{Im}\Phi < 0$ for all $x \neq 1/2$, the branch points $s_a$ lie in the lower complex $s$-plane.
Moreover, since $\ln\Phi$ varies most rapidly with $s$ near $x=1/2$, selecting $x_a$ to capture the variation of $f(x;s)$ across $s$ (Appendix~\ref{app:cubature}) naturally clusters them around $x=1/2$.
Expanding around this stationary point gives $|s_a - 4| \propto |x_a - 1/2|^2$, so the branch points $s_a$ accumulate quadratically toward $4 - \ii 0$ (Appendix~\ref{app:1d}).
The discrete sum of logarithms in Eq.~\eqref{eq:1d-log-sum} therefore resolves both the cusp in the real part and the onset of the imaginary part without introducing square roots explicitly.
With $24$ reference points, Eq.~\eqref{eq:headline-cubature} reaches a maximum relative error of $2.1\times 10^{-4}$ on $[0.5,16]$ (Fig.~\ref{fig:1d-bubble}b), three orders of magnitude below polynomial and RBF fits.

Above threshold on $[4.01,16]$, $\Phi(z(x);s)$ stays nonzero along the entire contour, so $f(x;s)$ is analytic in $s$ and Eq.~\eqref{eq:headline-cubature} converges exponentially to $4.8\times 10^{-6}$ with $24$ reference points, more than two orders of magnitude below Chebyshev (Fig.~\ref{fig:1d-bubble}b).
The approximation~\eqref{eq:headline-cubature} thus resolves the physical branch cut rather than smoothing it away.

Beyond threshold branch cuts, narrow resonances pose another common challenge.
Consider one-loop $gg\to HH$ in $(m_{HH},\cos\theta)$ with a heavy scalar $S$ ($M_S=500\,\mathrm{GeV}$, $\Gamma_S=10\,\mathrm{GeV}$), where the $s$-channel propagator $1/(s-M_S^2+\ii M_S\Gamma_S)$ enters the triangle contribution and interferes with the top-quark box.
Across this narrow peak, the spin-$0$ form factor $F_1^{\mathrm{BSM}}$ varies rapidly, so two-dimensional Chebyshev and RBF fits miss it ($87.5\%$ and $52.3\%$ median error at $r=49$).
Using the adaptive sparse grid of Ref.~\cite{Breso:2024vau}, median errors near $M_S$ drop from $25.5\%\text{--}58.6\%$ at $57\text{--}65$ evaluations to below $10^{-5}$ at $289\text{--}317$.
By contrast, $f(x_a;\bs)$ in Eq.~\eqref{eq:headline-cubature} retains this known $s$-channel propagator in the triangle contribution, so the resonance pole is built directly into the approximation.
With $r=49$ ($n=98$) across $m_{HH}\in[360,760]\,\mathrm{GeV}$ and scattering angle $|\cos\theta|\le 0.9$, SP reaches a median relative difference of $4.70\times 10^{-5}$, and $5.87\times 10^{-5}$ inside $M_S\pm 3\Gamma_S$ (Fig.~\ref{fig:1d-bubble}c, Table~\ref{tab:benchmarks}).

\section*{Two-Loop Contours, Cancellations, and Divergences}

At two loops, $\Phi_G(x;\bs)$ depends on multiple invariants and internal masses, so contour deformations (Appendix~\ref{app:cubature}) that obey the $-\ii 0$ prescription while pushing the zeros of $\Phi_G$ farther from physical kinematics preserve smoothness in $\bs$ over a wider domain and accelerate the convergence of Eq.~\eqref{eq:low-rank-sep} with $r$.

Approximating $f(x;\bs)$ accurately does not automatically give the same precision for $\cA_L(\bs)$.
When opposite signs or sharp peaks on $\cX_L$ make $|\cA_L(\bs)|$ much smaller than the root-mean-square magnitude of $f(x;\bs)$, a relative error $\delta$ in $f(x;\bs)$ can be amplified upon integration to $C_{\mathrm{int}}(\bs)\,\delta$, where Cauchy--Schwarz gives (Appendix~\ref{app:cubature})
\begin{equation}
  C_{\mathrm{int}}(\bs) =
  \frac{\bigl(\int_{\cX_L}\dd\mu(x)\bigr)^{1/2}
        \bigl(\int_{\cX_L}\dd\mu(x)\,|f(x;\bs)|^2\bigr)^{1/2}}
       {|\cA_L(\bs)|},
  \label{eq:c-int}
\end{equation}
which equals unity for a constant function and grows large under cancellations.

\begin{figure*}[t]
  \centering
  \includegraphics[width=\textwidth]{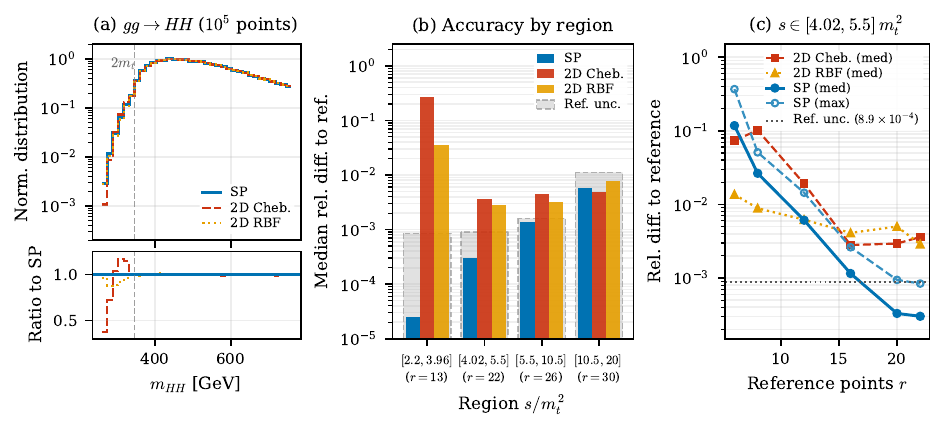}
  \caption{Two-loop $gg\to HH$ form factor ($g_t^3\lambda_3$, exact $m_t$ and $m_H$). (a) Invariant-mass spectrum in $m_{HH}$ normalized to its peak over the four regions of Table~\ref{tab:benchmarks} ($10^5$ points, excluding $3.96<s/m_t^2<4.02$), weighted by the PDF4LHC21 gluon luminosity~\cite{PDF4LHCWorkingGroup:2022cjn}, two-body phase space, and $|F_2^{(1)}|^2$, with the Chebyshev and RBF ratios to SP below. (b) Median relative difference against Cuhre reference values~\cite{Hahn:2004fe} across the same four regions, with shaded integration uncertainty. (c) Convergence on $s\in[4.02,5.50]\,m_t^2$ versus $r$.}
  \label{fig:2d-gghh}
\end{figure*}

To tame these cancellations locally while retaining the kinematic expansion~\eqref{eq:low-rank-sep}, $\cX_L$ is partitioned once, independently of $\bs$, into $P$ fixed subregions $\cP_1,\dots,\cP_P$, giving $\cA_L(\bs) = \sum_{b=1}^{P} I_b(\bs)$ with $I_b(\bs) = \int_{\cP_b}\dd\mu(x)\,f(x;\bs)$.
Opposite-sign oscillations cancel inside each $I_b(\bs)$, lowering the Cauchy--Schwarz factor (Appendix~\ref{app:cubature}).
Because each $\cP_b$ is fixed, integrating Eq.~\eqref{eq:low-rank-sep} over $\cP_b$ gives $I_b(\bs) \approx \sum_{j=1}^{r} c_j(\bs)\,I_b(\bs_j)$ with the same coefficients $c_j(\bs)$.
Selecting $r \le n \ll P$ representative subregions just as for the points $x_a$ (Appendix~\ref{app:cubature}) then replaces Eq.~\eqref{eq:headline-cubature} by
\begin{equation}
  \cA_L(\bs) \approx \sum_{a=1}^{n} w_a \, I_{b_a}(\bs),
  \label{eq:panel-cubature}
\end{equation}
so each new phase-space point requires integrating over only those $n$ subregions.

The expansion~\eqref{eq:low-rank-sep} applies equally to divergent bare amplitudes in $D = 4 - 2\epsilon$ dimensions.
Up to a kinematics-independent overall factor $\epsilon^{-p_G}$ ($p_G\in\{0,1\}$), every divergence arises on the fixed boundary $\partial\cX_L$~\cite{Xu:2026pnn}, so away from $\partial\cX_L$ each diagram admits a Taylor expansion,
\begin{equation}
  \epsilon^{p_G} f_G(x;\bs,\epsilon) = \sum_{m=0}^{k} \epsilon^m f_G^{(m)}(x;\bs) + \cO(\epsilon^{k+1}),
  \label{eq:dimreg-interior}
\end{equation}
where $k$ is the highest $1/\epsilon^k$ pole order among the diagrams.
Because every order $f_G^{(m)}(x;\bs)$ shares the same $\Phi_G(x;\bs)$ and varies smoothly with $\bs$, we determine a single $\epsilon$-independent set of coefficients $c_j(\bs)$ by matching the expansion~\eqref{eq:low-rank-sep} simultaneously for all $f_G^{(m)}$ ($m=0,\dots,k$) at $n \ge r$ points $x_a \notin \partial\cX_L$ (Appendix~\ref{app:cubature}).
By linearity of dimensional regularization, $\cA_L(\bs;\epsilon) \approx \sum_{j=1}^{r} c_j(\bs)\,\cA_L(\bs_j;\epsilon)$ then evaluates all $\epsilon$ poles and the finite part at once from the bare reference amplitudes.

\begin{figure*}[t]
  \centering
  \includegraphics[width=\textwidth]{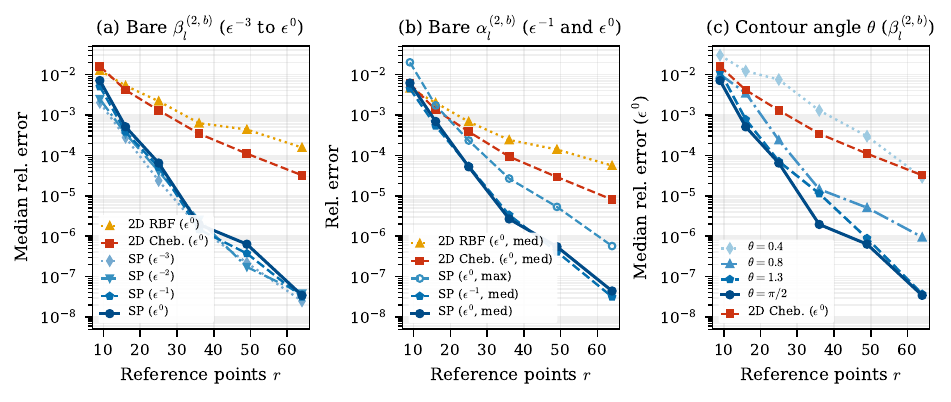}
  \caption{Bare two-loop $q\bar{q}\to\gamma\gamma$ helicity form factors (heavy-quark-loop contribution~\cite{Becchetti:2025rrz}) on $200$ test points across $s/m_t^2\in[0.8,2.0]$ and $-t/s\in[0.05,0.20]$. (a) Median relative error of $\beta_l^{(2,b)}$ from $1/\epsilon^3$ to $\epsilon^0$ versus $r$, compared with 2D Chebyshev and cubic RBF fits to $\epsilon^0$. (b) Median and maximum relative errors of $\alpha_l^{(2,b)}$ at $1/\epsilon$ and $\epsilon^0$, with the $\epsilon^0$ maximum normalized to the largest $\epsilon^0$ magnitude across the $200$ points. (c) Median error of the finite part of $\beta_l^{(2,b)}$ for rotation angles $\theta\in\{0.4,0.8,1.3,\pi/2\}$.}
  \label{fig:2d-qqaa}
\end{figure*}

\section*{Physical Applications}

This framework is demonstrated on three two-loop collider processes with exact heavy-quark mass $m_t$~\cite{Borowka:2016ehy,Heinrich:2024dnz,Becchetti:2025rrz,Xu:2026pnn}: the finite top-quark-loop contributions to Higgs-pair and triple-Higgs production in $D=4$ ($m_t = 173\,\mathrm{GeV}$), and bare diphoton amplitudes in $D=4-2\epsilon$ (Table~\ref{tab:benchmarks}).

\begin{figure*}[t]
  \centering
  \includegraphics[width=\textwidth]{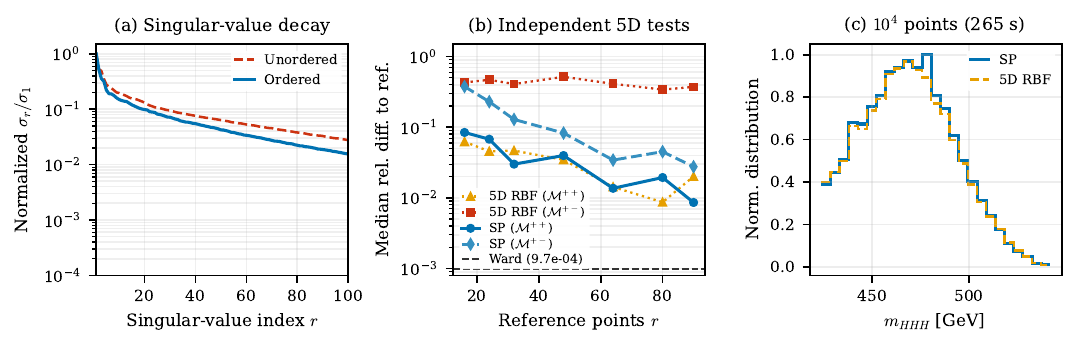}
  \caption{Two-loop $gg\to HHH$ amplitudes over five-dimensional kinematics ($g_t^3\lambda_4$, $36$ diagrams) on $s\ge 6\,m_t^2$ with all Higgs-pair invariants $s_{ij}<3.85\,m_t^2$. (a) Normalized singular values of the subregion integrals before and after Bose-symmetry ordering of the Higgs momenta. (b) Median relative difference on $10$ test points versus $r$, together with the Ward-identity violation of the reference amplitudes. (c) $m_{HHH}$ spectrum normalized to its peak, weighted by the PDF4LHC21 gluon luminosity~\cite{PDF4LHCWorkingGroup:2022cjn} and $|\cM^{++}|^2+|\cM^{+-}|^2$, comparing SP ($10^4$ points, $r=64$, $265\,\mathrm{s}$) and 5D RBF.}
  \label{fig:3d-gghhh}
\end{figure*}

\emph{Higgs-pair production.}---
The $24$-diagram top-coupling ($g_t^3\lambda_3$) contribution to $g(p_1)g(p_2)\to H(p_3)H(p_4)$~\cite{Heinrich:2024dnz} probes the trilinear Higgs coupling $\lambda_3$ through the two-loop spin-$2$ form factor $F_2^{(1)}(s,t)$~\cite{Borowka:2016ehy} across the top-pair threshold $m_{HH}=\sqrt{s}=2m_t$.
It is given by a six-dimensional integral in Schwinger parameters in terms of $s=(p_1+p_2)^2$ and $t=(p_1-p_3)^2$.
Below $2m_t$, $f(x;\bs)$ is real and requires no contour deformation; above threshold, a contour deformation (Appendix~\ref{app:cubature}) keeps $f(x;\bs)$ smooth, and Eq.~\eqref{eq:headline-cubature} applies directly without subregion partitioning.
Across $s\in[2.20,3.96]\,m_t^2$, $13$ reference amplitudes ($n=26$) agree with direct numerical integration~\cite{Hahn:2004fe} to a median relative difference of $2.45\times 10^{-5}$, three to four orders of magnitude below Chebyshev and cubic RBF fits, while just above $2m_t$ with $22$ reference amplitudes the median difference is $3.02\times 10^{-4}$ (Fig.~\ref{fig:2d-gghh}b,c, Table~\ref{tab:benchmarks}).
At higher energies up to $s = 20\,m_t^2$, all methods reach the $\sim 1\%$ numerical integration uncertainty (Table~\ref{tab:benchmarks}).
Over the $m_{HH}$ spectrum weighted by the gluon luminosity~\cite{PDF4LHCWorkingGroup:2022cjn} (Fig.~\ref{fig:2d-gghh}a), the Chebyshev error below $2m_t$ causes deviations up to $63\%$ from SP near the Higgs-pair threshold, while SP evaluates $10^5$ points in $16.9\,\mathrm{s}$ on a laptop.

\emph{Bare diphoton amplitudes.}---
We next consider the eight-diagram heavy-quark-loop contribution to bare $q(p_1)\bar{q}(p_2)\to\gamma(p_3)\gamma(p_4)$ in $D=4-2\epsilon$, evaluating the two independent bare helicity form factors $\beta_l^{(2,b)}$ ($1/\epsilon^3$ to $\epsilon^0$) and $\alpha_l^{(2,b)}$ ($1/\epsilon$ and $\epsilon^0$) in the notation of Ref.~\cite{Becchetti:2025rrz}.
While the triangle and self-energy diagrams satisfy $\Phi_G > 0$ for real Schwinger parameters, the two box diagrams carry an $s$-channel term proportional to $-\alpha_a\alpha_b(\alpha_t+\alpha_{t'})s/\cU_G$ inside $\Phi_G$ that can cause $\Phi_G$ to vanish inside the simplex at physical $s > 0$.
Here $\cU_G$ is the first Symanzik polynomial, $\alpha_a,\alpha_b$ are the Schwinger parameters of the massless $s$-channel quark lines, and $\alpha_t,\alpha_{t'}$ are those of the heavy-quark loop.
Rotating $\alpha_a = \xi_a\ee^{\ii\theta}$ and $\alpha_b = \xi_b\ee^{\ii\theta}$ ($\theta\in(0,\pi/2]$) keeps all boundaries fixed while preserving $\operatorname{Im}\Phi_G < 0$ (Appendix~\ref{app:cubature}).
At $\theta = \pi/2$, $-\alpha_a\alpha_b = \xi_a\xi_b > 0$ reverses the sign of the $s$-channel term and pushes all zeros of $\Phi_G$ into $\operatorname{Re}s < 0$.

Compared with the analytic series of Ref.~\cite{Becchetti:2025rrz} on $200$ independent points, rotating to $\theta=\pi/2$ with $64$ reference amplitudes improves the $\epsilon^0$ precision of $\beta_l^{(2,b)}$ by nearly three orders of magnitude relative to $\theta=0.4$ (Fig.~\ref{fig:2d-qqaa}c).
From $n=128$ points $x_a \in \cX_L$, one set of coefficients $c_j(\bs)$ yields all poles and finite parts to $(2.5\text{--}4.4)\times 10^{-8}$ median error; on finite parts, this improves on 2D Chebyshev and cubic RBF fits by two to four orders of magnitude (Fig.~\ref{fig:2d-qqaa}a,b, Table~\ref{tab:benchmarks}).
Evaluating $10^5$ phase-space points then takes $21.1\,\mathrm{s}$ on a laptop.

\emph{Triple-Higgs production.}---
Finally, the $36$-diagram $g_t^3\lambda_4$ contribution to $g(p_1)g(p_2)\to H(p_3)H(p_4)H(p_5)$~\cite{Plehn:2005nk,Maltoni:2014eza,deFlorian:2019app,Campbell:2025llb,Xu:2026pnn} probes the quartic Higgs coupling $\lambda_4$ through a six-dimensional integral in Schwinger parameters over five-dimensional kinematics on $s\ge 6\,m_t^2$ with all Higgs-pair invariants $s_{ij} < 3.85\,m_t^2$ (Appendix~\ref{app:s3}).
Strong internal cancellations require partitioning $\cX_L$ into $P=1500$ subregions, reducing the Cauchy--Schwarz factor by nearly two orders of magnitude for the gluon helicity amplitudes $\cM^{++}$ and $\cM^{+-}$ (Table~\ref{tab:benchmarks}, Appendix~\ref{app:cubature}).
Because the three final-state Higgs bosons are identical, ordering their momenta $(p_3,p_4,p_5)$ by their pair invariant masses maps all six permutations into a single fundamental domain and reduces kinematic variation across phase space (Fig.~\ref{fig:3d-gghhh}a, Appendix~\ref{app:s3}).
Over five-dimensional kinematics with $64$ reference amplitudes, Eq.~\eqref{eq:panel-cubature} achieves median differences of $1.37\%$ in $\cM^{++}$ and $3.43\%$ in the suppressed helicity amplitude $\cM^{+-}$, compared with $1.43\%$ and $41.2\%$ for five-dimensional cubic RBF (Fig.~\ref{fig:3d-gghhh}b, Table~\ref{tab:benchmarks}).
Evaluating $10^4$ phase-space points for the $m_{HHH}$ spectrum then takes $265\,\mathrm{s}$ on a laptop, versus $7.0\,\mathrm{s}$ per point for direct integration (Fig.~\ref{fig:3d-gghhh}c).

\section*{Summary and Outlook}

In this Letter, we have shown that multiloop scattering amplitudes can be reconstructed across phase space from a small set of reference amplitudes in Schwinger parameters.
Because the integration domain is fixed and kinematic invariants enter linearly, physical thresholds and dimensional-regularization poles remain explicit, and even narrow resonances may be retained directly alongside continuum contributions.

Since the framework places no restriction on how the reference amplitudes are obtained, it pairs naturally with modern analytic and numerical calculations.
Once those few reference points are available, evaluating $10^4\text{--}10^5$ two-loop phase-space points takes seconds to minutes on a personal laptop.
This helps bring differential distributions for multiscale processes such as multi-Higgs, $t\bar{t}H$, and massive diboson production within reach even without complete analytic expressions for the loop amplitudes, supporting precision studies at the HL-LHC~\cite{ZurbanoFernandez:2020cco}.
A promising avenue for future work is to combine this representation with ideas from cybernetics, such as Kalman filtering, to separate the physical amplitude from numerical integration noise.
Using the resulting uncertainty estimates to guide where reference amplitudes are evaluated will further extend fast precision predictions across physical thresholds and strong cancellations from inexpensive numerical inputs.

\section*{Acknowledgments}

Yingxuan Xu is supported by the Deutsche Forschungsgemeinschaft (DFG, German Research Foundation) under grant 396021762---TRR~257.

\section*{AI Use Disclosure}

During this work, the author used Claude Opus 5.5 (Anthropic) to assist with coding, refactoring, and debugging of the numerical software. The author designed the mathematical framework and algorithms, directed all implementation tasks, independently verified the code and numerical results, and takes full responsibility for the content of the manuscript.

\renewcommand{\bibfont}{\footnotesize}
\setlength{\bibsep}{0pt}
\bibliography{references}

\appendix
\setcounter{secnumdepth}{1}

\section{One-Loop Bubble Example}
\label{app:1d}

For the renormalized equal-mass one-loop bubble~\eqref{eq:bubble-def} ($m=1$), the exact analytic value is
\begin{equation}
  I(s) =
  \begin{cases}
    2 - 2\tau \arctan(1/\tau), & 0 < s < 4, \\
    2 - \beta \ln\!\dfrac{1+\beta}{1-\beta} + \ii\pi\beta, & s > 4,
  \end{cases}
  \label{eq:app-1d-exact}
\end{equation}
with $\tau = \sqrt{4/s - 1}$, $\beta = \sqrt{1 - 4/s}$, and $I(4)=2$.

Along the contour~\eqref{eq:1d-contour}, expanding the complex branch point $s_a = \Bigl(z(x_a)[1-z(x_a)]\Bigr)^{-1}$ around $x_a = 1/2$ gives
$s_a - 4 = 16(1 - \lambda^2/4 - \ii\lambda)(x_a - 1/2)^2 + \cO\bigl((x_a - 1/2)^4\bigr)$.
Because $\operatorname{Im}(s_a - 4) < 0$ for $\lambda > 0$, the branch points $s_a$ approach $s=4$ quadratically from the lower half of the complex $s$-plane.

\section{Weights, Error Bounds, and Contours}
\label{app:cubature}

\paragraph*{Points and weights.}
Consider $N$ quadrature points $\tilde{x}_q \in \cX_L$ (with weights $\tilde{\omega}_q$) and $K$ candidate kinematic points $\tilde{\bs}_k$.
In the weighted sample matrix $Y_{q,k} = \sqrt{|\tilde{\omega}_q|}\,f(\tilde{x}_q;\tilde{\bs}_k)$, each column corresponds to a kinematic point $\tilde{\bs}_k$ and each row to a Schwinger-parameter point $\tilde{x}_q$.
Dividing each column of $Y$ by its Euclidean norm $\tilde{\rho}_k$ yields $\hat{Y}_{q,k} = Y_{q,k}/\tilde{\rho}_k$.
Selecting $r$ columns determines which reference amplitudes $\cA_L(\bs_j)$ to compute, while selecting $n$ rows fixes the points $x_a$ used to evaluate new kinematics.
Specifically, column-pivoted QR~\cite{Drmac:2016qdeim} on $\hat{Y}$ picks $\bs_1,\dots,\bs_r$ with column norms $\rho_j$ of $Y$; applying it to $U_n^{\dagger}$ ($n$ leading left singular vectors of $\hat{Y}$) picks $x_1,\dots,x_n$ with weights $\omega_a$, forming the $n\times r$ submatrix $A$ of $\hat{Y}$ on those entries.
Solving Eq.~\eqref{eq:low-rank-sep} in weighted least squares gives $M_{ja} = \rho_j^{-1}(A^+)_{ja}\sqrt{|\omega_a|}$ via the pseudoinverse $A^+$, and hence the weights in Eq.~\eqref{eq:headline-cubature},
\begin{equation}
  w_a = \sqrt{|\omega_a|}\sum_{j=1}^{r} (A^+)_{ja}\,\frac{\cA_L(\bs_j)}{\rho_j}.
  \label{eq:app-weights}
\end{equation}

For multicomponent amplitudes $\alpha$ (such as the helicities of $gg\to HHH$), all components share the same reference kinematics $\bs_j$ and Schwinger points $x_a$ (or subregions $\cP_{b_a}$), while retaining component-specific coefficients $c_j^{(\alpha)}(\bs)$ and weights $w_{a,\alpha}$.
To obtain them, the normalized matrices $\hat{Y}^{(\alpha)}$ are stacked vertically to select shared $\bs_j$, yielding the singular values in Fig.~\ref{fig:3d-gghhh}a, concatenated horizontally to select shared $x_a$ (or $\cP_{b_a}$), and passed separately via each submatrix $A^{(\alpha)}$ into Eq.~\eqref{eq:app-weights}.
For subregion sums~\eqref{eq:panel-cubature}, $f(\tilde{x}_q;\tilde{\bs}_k)$ is replaced by $I_q(\tilde{\bs}_k)$ with unit weights.
By contrast, for bare amplitudes~\eqref{eq:dimreg-interior}, all form factors, diagrams $G$, and orders $m=0,\dots,k$ share $\bs_j$, $x_a \notin \partial\cX_L$ ($n=2r$), and a single $\epsilon$-independent set of coefficients $c_j(\bs)$.
To construct $A$, the nonvanishing $f_G^{(m)}(\tilde{x}_q;\bs_j)$ are normalized by their root-mean-square magnitude across $\bs_j$ and stacked vertically into a matrix with $r$ columns.
We retain the first $n=2r$ distinct points $x_a$ ordered by column-pivoted QR on $U^{\dagger}$ (its leading left singular vectors), collecting nonvanishing entries there into $A$.

\paragraph*{Error bounds.}
To determine how approximation errors in Eq.~\eqref{eq:low-rank-sep} propagate upon integration at kinematics $\bs$, let $g_q = f(\tilde{x}_q;\bs)$ on a quadrature rule with nodes $\tilde{x}_q$ and weights $\tilde{\omega}_q$, or $g_q = I_q(\bs)$ with $\tilde{\omega}_q=1$ for $N=P$ subregions.
Define $\|g\|_{\tilde{\omega}} \equiv \bigl(\sum_q |\tilde{\omega}_q|\,|g_q|^2\bigr)^{1/2}$, and consider any approximation $\tilde{g}_q$ satisfying $\|g-\tilde{g}\|_{\tilde{\omega}} \le \delta \|g\|_{\tilde{\omega}}$.
By the Cauchy--Schwarz inequality,
\begin{equation}
  \frac{\bigl|\sum_q \tilde{\omega}_q(g_q-\tilde{g}_q)\bigr|}{\bigl|\sum_q \tilde{\omega}_q g_q\bigr|}
  \le \frac{\bigl(\sum_q |\tilde{\omega}_q|\bigr)^{1/2} \|g-\tilde{g}\|_{\tilde{\omega}}}{\bigl|\sum_q \tilde{\omega}_q g_q\bigr|}
  \le C_{\mathrm{grid}}\,\delta,
  \label{eq:app-cs}
\end{equation}
where $C_{\mathrm{grid}} = (\sum_q |\tilde{\omega}_q|)^{1/2}\|g\|_{\tilde{\omega}} / |\sum_q \tilde{\omega}_q g_q|$.
For positive-weight rules, $C_{\mathrm{grid}}\to C_{\mathrm{int}}(\bs)$ under refinement, while unit-weight subregions ($N=P$) give $C_{\mathrm{sub}}(\bs) = \sqrt{P}\bigl(\sum_{b=1}^{P}|I_b(\bs)|^2\bigr)^{1/2}/|\cA_L(\bs)|$.
For rules with positive and negative weights such as degree-$9$ Cuhre~\cite{Hahn:2004fe}, $\sum_q|\tilde{\omega}_q|/|\sum_q \tilde{\omega}_q| > 1$ enters $C_{\mathrm{grid}}$ directly (even for a constant function).

\begin{table*}[t]
  \caption{Relative differences for SP, two-dimensional Chebyshev, and cubic RBF across all benchmark processes from $r$ reference amplitudes ($n$ points or subregions). Here $C_{\mathrm{grid}}$ [Eq.~\eqref{eq:app-cs}] is given at one point ($gg\to HH$) or as the median with $C_{\mathrm{sub}}$ in parentheses ($gg\to HHH$). For $q\bar{q}\to\gamma\gamma$, rows show $\epsilon^0$ (max relative to the largest $\epsilon^0$ value); pole medians are $(2.48,3.80,3.17)\times 10^{-8}$ for $\beta_l^{(2,b)}$ ($\epsilon^{-3,-2,-1}$) and $3.17\times 10^{-8}$ for $\alpha_l^{(2,b)}$ ($\epsilon^{-1}$). Dashes mark omitted columns ($C_{\mathrm{grid}}$ or five-dimensional Chebyshev) or analytic references in the last column (which otherwise lists median integration error estimates for $gg\to HH$, series truncation bounds for $q\bar{q}\to\gamma\gamma$, or median Ward-identity violations for $gg\to HHH$).}
  \label{tab:benchmarks}
  \begin{ruledtabular}
  \footnotesize
  \begin{tabular}{llccccccc}
    Process / Region & Quantity & $r$ ($n$) & $C_{\mathrm{grid}}$ ($C_{\mathrm{sub}}$) & SP med & SP max & Cheb med & RBF med & Unc.\ / Ward \\
    \hline
    $gg\to HH$ (with $S$), $[360,760]\,\mathrm{GeV}$ & $F_1^{\mathrm{BSM}}$ & $49$ ($98$) & --- & $4.70\times 10^{-5}$ & $1.85\times 10^{-3}$ & $8.75\times 10^{-1}$ & $5.23\times 10^{-1}$ & --- \\
    \hline
    $gg\to HH$, $[2.20,3.96]\,m_t^2$ & $F_2^{(1)}$ & $13$ ($26$) & $32.0$ & $2.45\times 10^{-5}$ & $2.13\times 10^{-4}$ & $2.70\times 10^{-1}$ & $3.49\times 10^{-2}$ & $8.48\times 10^{-4}$ \\
    $gg\to HH$, $[4.02,5.50]\,m_t^2$ & $F_2^{(1)}$ & $22$ ($44$) & $70.8$ & $3.02\times 10^{-4}$ & $8.41\times 10^{-4}$ & $3.60\times 10^{-3}$ & $2.88\times 10^{-3}$ & $8.94\times 10^{-4}$ \\
    $gg\to HH$, $[5.50,10.5]\,m_t^2$ & $F_2^{(1)}$ & $26$ ($52$) & $71.2$ & $1.40\times 10^{-3}$ & $3.11\times 10^{-3}$ & $4.54\times 10^{-3}$ & $3.26\times 10^{-3}$ & $1.61\times 10^{-3}$ \\
    $gg\to HH$, $[10.5,20.0]\,m_t^2$ & $F_2^{(1)}$ & $30$ ($60$) & $101.2$ & $5.90\times 10^{-3}$ & $2.03\times 10^{-2}$ & $4.83\times 10^{-3}$ & $7.84\times 10^{-3}$ & $1.11\times 10^{-2}$ \\
    \hline
    $q\bar{q}\to\gamma\gamma$, $[0.80,2.00]\,m_t^2$ & $\beta_l^{(2,b)}$ ($\epsilon^0$) & $64$ ($128$) & --- & $3.44\times 10^{-8}$ & $4.94\times 10^{-7}$ & $3.22\times 10^{-5}$ & $1.56\times 10^{-4}$ & $7.08\times 10^{-11}$ \\
    $q\bar{q}\to\gamma\gamma$, $[0.80,2.00]\,m_t^2$ & $\alpha_l^{(2,b)}$ ($\epsilon^0$) & $64$ ($128$) & --- & $4.42\times 10^{-8}$ & $5.71\times 10^{-7}$ & $8.04\times 10^{-6}$ & $5.58\times 10^{-5}$ & $7.08\times 10^{-11}$ \\
    \hline
    $gg\to HHH$, $s\in[6,9.985)\,m_t^2$ & $\cM^{++}$ & $64$ ($128$) & $222.9$ ($4.34$) & $1.37\times 10^{-2}$ & $1.52\times 10^{-1}$ & --- & $1.43\times 10^{-2}$ & $9.75\times 10^{-4}$ \\
    $gg\to HHH$, $s\in[6,9.985)\,m_t^2$ & $\cM^{+-}$ & $64$ ($128$) & $408.4$ ($6.16$) & $3.43\times 10^{-2}$ & $5.13\times 10^{-1}$ & --- & $4.12\times 10^{-1}$ & $9.75\times 10^{-4}$ \\
    $gg\to HHH$, $s\in[6,9.985)\,m_t^2$ & $\cM^{++}$ & $90$ ($180$) & $222.9$ ($4.34$) & $8.60\times 10^{-3}$ & $6.49\times 10^{-2}$ & --- & $2.01\times 10^{-2}$ & $9.75\times 10^{-4}$ \\
    $gg\to HHH$, $s\in[6,9.985)\,m_t^2$ & $\cM^{+-}$ & $90$ ($180$) & $408.4$ ($6.16$) & $2.76\times 10^{-2}$ & $2.64\times 10^{-1}$ & --- & $3.72\times 10^{-1}$ & $9.75\times 10^{-4}$ \\
  \end{tabular}
  \end{ruledtabular}
\end{table*}

\paragraph*{Two-loop contours.}
Above threshold in $gg\to HH$, the contour deformation along $-\ii\lambda\,\partial_x\Phi_G$ uses $\lambda(\bs)=\lambda_0/s$ with a single constant $\lambda_0 > 0$ per region across all diagrams to enforce $\operatorname{Im}\Phi_G < 0$ near $\Phi_G = 0$.
In each Hepp sector of $gg\to HHH$, let $\Omega_G \sim s$ be $\Phi_G$ rescaled by a positive polynomial.
Working in units $m_t = 1$, each sector coordinate $x_i\in[0,1]$ is deformed as
\begin{equation}
  z_i = x_i - \ii\,\frac{\lambda_{0,G,i}x_i(1-x_i)\,\partial_{x_i}\Omega_G}{s\bigl[\Omega_G^2 + \tfrac{1}{4}\sum_j(\partial_{x_j}\Omega_G)^2 + S_G^2\bigr]},
  \label{eq:app-gghhh-contour}
\end{equation}
where $S_G>0$ is a mass- and kinematics-dependent damping scale and $\lambda_{0,G,i} > 0$ are fixed constants. Since $\Omega_G \sim s$, the quadratic denominator terms together with $\lambda_{0,G,i}/s$ suppress the deformation at high energy while fixing $x_i=0,1$ and respecting $-\ii 0$.

For bare two-loop $q(p_1)\bar{q}(p_2)\to\gamma(p_3)\gamma(p_4)$, normalized as in Table~4 of Ref.~\cite{Becchetti:2025rrz} at scale $\mu_0=m_t$ and order $n_h e_q^2 C_F T_R$, Eq.~\eqref{eq:dimreg-interior} requires $k=3$ with $p_G=0$ for boxes and $p_G=1$ for triangles and self-energies.
In each box diagram, set $\alpha_a = \xi_a\ee^{\ii\varphi}$ and $\alpha_b = \xi_b\ee^{\ii\varphi}$ ($\varphi\in(0,\theta]$, $\theta\le\pi/2$) for the two massless $s$-channel quark lines, let $\alpha_t,\alpha_{t'}$ denote the heavy-quark loop parameters, and keep all other parameters real and positive.
The first Symanzik polynomial then reads $\cU_G = u_0 + u_1\ee^{\ii\varphi}$ ($u_0,u_1 > 0$), giving
\begin{equation}
  \Phi_G = (\alpha_t + \alpha_{t'})m_t^2
  + \frac{a_t(-t) - c_s s\,\ee^{2\ii\varphi}}{u_0 + u_1\ee^{\ii\varphi}},
  \label{eq:app-box-phi}
\end{equation}
with $a_t > 0$ (and $t\leftrightarrow u=(p_1-p_4)^2$ for the crossed box) and $c_s = \xi_a \xi_b(\alpha_t + \alpha_{t'}) > 0$.
Hence,
\begin{equation}
  \operatorname{Im}\Phi_G = -\frac{\sin\varphi}{|\cU_G|^2}[u_1(c_s s-a_t t)+2u_0 c_s s\cos\varphi] < 0
  \label{eq:app-box-im}
\end{equation}
everywhere inside the simplex for $\varphi\in(0,\pi/2]$, respecting the $-\ii 0$ prescription.
At $\varphi=\theta=\pi/2$, $\operatorname{Re}\Phi_G > 0$ also holds, placing $\Phi_G=0$ at $\operatorname{Re} s < 0$.

\paragraph*{Numerical setup.}
All Higgs processes use $n=2r$ points or subregions with $m_t=173\,\mathrm{GeV}$ ($m_H=125\,\mathrm{GeV}$ at one loop and $m_H^2/m_t^2 = 12/23$ at two loops).
For one-loop $gg\to HH$ with $S$, $F_1^{\mathrm{BSM}} = [3m_H^2/(s-m_H^2) + M_S^2/(s-M_S^2+\ii M_S\Gamma_S)]F_{\triangle}(s) + F_{\square}(s,t)$ is evaluated via \textsc{Package-X}~\cite{Patel:2015tea} using Ref.~\cite{Plehn:1996wb}, selecting $r=49$ reference amplitudes from $K=279$ candidate points and testing on $300$ points ($|\cos\theta|\le 0.9$).
For two-loop $gg\to HH$, Cuhre~\cite{Hahn:2004fe} reference amplitudes are selected from $K=256$ candidate points per region and tested on $46$ points.
For bare $q\bar{q}\to\gamma\gamma$, reference amplitudes use a $\sqrt{r}\times\sqrt{r}$ Chebyshev grid~\cite{Becchetti:2025rrz}, tested on $200$ points across $-t/s\in[0.05,0.20]$.
For two-loop $gg\to HHH$, $\cX_L$ is partitioned into $P=1500$ subregions across $K=256$ candidate points; for the convergence and $10$-point tests, $108$ Cuhre amplitudes (each evaluated with $18{,}000$ adaptive subregions) are precomputed, from which $r=64$ or $90$ enter the reconstruction.
The Chebyshev and RBF comparisons, PDF4LHC21~\cite{PDF4LHCWorkingGroup:2022cjn} luminosity weighting ($\sqrt{s_{\mathrm{had}}}=13.6\,\mathrm{TeV}$, $\mu_F=\sqrt{s}/2$), Ward-identity checks, tutorial notebook, code, and data appear in the arXiv ancillary files.

\section{Three-Higgs Kinematics and Bose Symmetry}
\label{app:s3}

For $g(p_1)g(p_2)\to H(p_3)H(p_4)H(p_5)$ in the center-of-mass frame with incoming gluons along $\pm\hat{\bm{z}}$, fixing rotations about $\hat{\bm{z}}$ places $p_3$ in the $x\ge 0$, $y=0$ half-plane and leaves five variables $(s, s_{34}, s_{45}, \cos\theta_3, \phi_4)$.
Here $s=(p_1+p_2)^2$, $s_{ij}=(p_i+p_j)^2$, $\theta_3$ is the polar angle of $p_3$ relative to $+\hat{\bm{z}}$, and $\phi_4$ is the azimuthal angle of $p_4$ around $p_3$ measured from $(\cos\theta_3,0,-\sin\theta_3)$ in the $(p_1,p_3)$ plane toward $+\hat{\bm{y}}$.
Restricting all pairs to $s_{ij}<3.85\,m_t^2$ keeps every Higgs-pair subchannel below its $4\,m_t^2$ top-pair threshold, and via $s_{34}+s_{35}+s_{45}=s+3m_H^2$ limits $s < 9.985\,m_t^2$ for $m_H^2/m_t^2 = 12/23$.

Permuting $(p_3,p_4,p_5)\to(p_3',p_4',p_5')$ so that $s_{34}' \ge s_{45}' \ge s_{35}'$ removes the sixfold Bose-symmetry redundancy without changing the amplitude.
Because this generally moves $p_3'$ out of the $x\ge 0$, $y=0$ half-plane, a beam-axis rotation $R_z(\psi)$ returns it there and defines $(\theta_3',\phi_4')$.
Evaluating $\cM_{\mathrm{ord}}^{h_1 h_2}$ at $R_z(\psi)p'$ transfers $R_z^\mathsf{T}(\psi)$ by rotational invariance onto the incoming gluon polarization vectors along $\pm\hat{\bm{z}}$; for helicities $h_1,h_2\in\{+1,-1\}$, the two polarization vectors acquire a combined helicity phase $\ee^{\ii(h_1-h_2)\psi}$, giving $\cM_{\mathrm{ord}}^{h_1 h_2} = \ee^{\ii(h_1-h_2)\psi}\cM^{h_1 h_2}$, or
\begin{equation}
  \cM^{h_1 h_2} = \ee^{-\ii(h_1-h_2)\psi}\,\cM^{h_1 h_2}_{\mathrm{ord}}.
  \label{eq:app-bose}
\end{equation}

\end{document}